\documentclass[conference,onecolumn]{IEEEtran}
\IEEEoverridecommandlockouts

\usepackage{cite}
\usepackage{amsmath,amssymb,amsfonts}
\usepackage{algorithmic}
\usepackage{graphicx}
\usepackage{textcomp}
\usepackage{xcolor}
\usepackage{booktabs}
\usepackage{multirow}
\usepackage{url}
\usepackage[colorlinks=true,linkcolor=blue,citecolor=blue,urlcolor=blue]{hyperref}

\newcommand{\X}{\mathcal{X}}

\begin{document}

\title{Microservice Graph Completion via GPU-Accelerated Sparse Tensor Factorization\thanks{This work was supported by the Fundamental and Interdisciplinary Disciplines Breakthrough Plan of the Ministry of Education of China under Grant JYB2025XDXM701.}}

\author{
\IEEEauthorblockN{
Qicong Hu\textsuperscript{1,*}\quad
Yaping He\textsuperscript{1}\quad
Fanxu Zeng\textsuperscript{2}\quad
Hongwei Sun\textsuperscript{3}
}
\IEEEauthorblockA{
\textsuperscript{1}\textit{College of Computer and Information Science,
Southwest University}, Chongqing, China\\
a1634688370@email.swu.edu.cn;
hyp15823653754@email.swu.edu.cn\\
\textsuperscript{2}\textit{School of Artificial Intelligence,
Chongqing Technology and Business University}, Chongqing, China\\
zeng200711142118@163.com\\
\textsuperscript{3}\textit{Dongfang Electronics Co., Ltd.}\\
sunhongwei0721@163.com
}
\thanks{\textsuperscript{*}Corresponding author: Qicong Hu (a1634688370@email.swu.edu.cn).}
}

\maketitle

\begin{abstract}
Large microservice applications generate time-varying call graphs whose scale and sparsity make missing-interaction recovery computationally demanding. Distributed tracing may sample requests or lose spans, while a caller--callee matrix at one instant discards recurring temporal structure. This paper models a sequence of call graphs as a sparse third-order tensor and presents a GPU-accelerated canonical polyadic (CP) factorization method for completing its missing entries. The method combines a three-mode block-stratified schedule, a locality-oriented blocked coordinate layout, and warp-cooperative fused stochastic updates. The schedule prevents inter-block factor conflicts, while assigning one observation to each warp exposes parallelism across rank coordinates and improves factor-row access locality. We construct a $25{,}134\times25{,}134\times720$ tensor with 11.60 million observed entries from the Alibaba Microservices 2022 call graph and use a fixed 70/10/20 training, validation, and test split. On an NVIDIA GeForce RTX 3050 Laptop GPU, the full training set reaches a test RMSE of 0.169038 at rank 256, while the maximum measured throughput is 473.721 million tuples per second.
\end{abstract}


\section{Introduction}
Microservice applications generate call graphs that evolve with traffic, deployments, and failures. Recovering these graphs supports dependency discovery, capacity planning, and fault localization. Distributed tracing samples requests, while instrumentation and context propagation can lose or duplicate call records. Alibaba production traces exhibit both sampling and topological inconsistencies \cite{luo2021alibaba,huye2024casper}. Missing edges are therefore not necessarily true non-interactions, motivating completion models that exploit service dependencies and temporal recurrence.

We represent the trace as a sparse tensor $\X\in\mathbb{R}^{N\times N\times T}$, whose modes are caller service, callee service, and time slice. The first two modes use the same global IDs for the same $N$ microservices, while their factor matrices remain distinct to preserve asymmetric calling and serving roles. This representation is related to temporal tensors previously used for user--service QoS prediction \cite{wu2026fuzzy,zhang2014qos,li2015tucker,zhang2019recurrent}, but replaces the user--service relation with an asymmetric service dependency. A low-rank canonical polyadic (CP) model then shares evidence across callers, callees, and workload regimes to estimate unobserved entries~\cite{kolda2009tensor}.

The computational challenge is that production traces are large, highly sparse, and skewed toward a small number of popular services. A stochastic CP update touches one row of each factor matrix. Concurrent GPU threads may therefore write the same caller, callee, or time row; serializing all such writes wastes parallelism, whereas uncoordinated writes are incorrect. Moreover, coordinate-format entries induce irregular factor accesses and provide little reuse. General sparse GPU frameworks optimize MTTKRP and CP kernels \cite{liu2017fcoo,phipps2019genten,liu2024hpcsf}, but they do not exploit the caller--callee--time block structure for this completion workload.

This paper makes the following contributions:
\begin{itemize}
    \item We formulate temporal microservice graph completion as standard sparse CP factorization. The model preserves asymmetric caller and callee roles and recovers held-out tensor entries.
    \item We design a GPU execution method that combines conflict-isolated three-mode strata, a blocked coordinate layout, and warp-cooperative fused updates. A skew-aware block assignment balances heavy-tailed service degrees without materializing dense tensors.
    \item We evaluate the method on the Alibaba Microservices 2022 call graph using a fixed 70/10/20 split and four nested training subsets. Across ranks 32--256, the full training set reduces test RMSE from 0.175363 to 0.169038, and the implementation reaches up to 473.721 Mtuple/s on an RTX 3050 Laptop GPU.
\end{itemize}

\section{Related Work}
\subsection{Temporal Tensor Completion and Graph Analysis}
Temporal tensor models recover missing observations in service QoS and traffic data \cite{zhang2014qos,li2015tucker,zhang2019recurrent,yang2026overview,wu2025cauchy,wu2026hyperbolic}. Biases, adaptive learning depth, and regularization improve temporal representation \cite{luo2020biased,wu2024bntucker,luo2021depth,wu2022diverse,wu2024fine,wu2021instance,chen2021momentumqos}. Directed-network models incorporate temporal relations, accelerated learning, convolution biases, tensor rings, and proximal optimization \cite{luo2022dwdn,wu2026temporalrelations,wu2026fuzzy,wu2022pid,wang2025convbias,wang2026ring,liao2025crypto,chen2025pidwheel,wu2021hidden,wu2021cacpid,zeng2024fast,wang2024ringlink,liao2024communication}; related tensor models support dynamic community detection \cite{fang2025community,fang2024rescal}. Our tensor preserves caller and callee roles through separate factors sharing one service ID space.

In dynamic service {QoS} estimation, latent-factor models use data characteristics, multiple loss norms, and neighborhoods to infer missing user--service observations \cite{wu2022dataqos,wu2023doublenorm,wu2022posteriorqos}. Tensor variants model time explicitly through adaptive biases, sampling-based neighborhood regularization, and spatiotemporal graph convolution \cite{xu2025adaptivebias,xu2026samplingqos,luo2026spatiotemporalqos}. Accelerated updates offer a complementary way to fit these models \cite{chen2024nesterovqos}. Related work uses temporal constraints or Kalman filtering to recover sparse observations in traffic and other time-varying data \cite{chen2025fourthorder,yang2025trafficimputation,yuan2023kalman}. Attention-based forecasting also captures dependencies across operational time series \cite{li2024itoperations}.

Neural and graph-based models capture nonlinear or higher-order interactions \cite{luo2023neulft,tang2025neuraltucker,tang2025antucf,wu2025modeaware,liao2025causal,bi2025graphmixer,bi2025graphpool,liao2026recurrent,wu2021neuraldirected,zhang2025predictionsampling,wu2026battery,ji2025behavior,pan2025motion,huang2026vktnet,mao2019complex,mao2023simvgnets,mao2023visibility}, while tensor-based compression reduces neural-model storage and computation \cite{he2026survey,he2026adaptive,he2026tensor,he2027lossless,he2027residual,feng2026triple}, with knowledge distillation also supporting lightweight classifiers \cite{he2025remote}. Our focus is GPU execution of compact, observation-wise CP completion. Alibaba trace analyses characterize service dependencies and repair missing or duplicate call records \cite{luo2021alibaba,huye2024casper}; we aggregate cleaned calls to learn recurring cross-trace interactions.

To enrich latent representations, neural tensor models use self-attention or accelerated neural factor learning \cite{xu2025attentiontensor,hou2026multiattention,li2026neuraltensor}. Neural latent-factor models also learn nonlinear structure from sparse observations through neural mappings and multilayer prediction sampling \cite{lin2025neuralfactors,wu2024multilayer}. Graph-aware factorization adds neighborhood information to the latent features \cite{wu2023graphfactors,bi2023twostream}. Graph convolution extends this idea by aggregating spatiotemporal signals in tensor or time--frequency representations, and by learning from local structure in undirected weighted graphs \cite{wang2026graphtensor,wang2026timefrequency,chen2025resonatedgraph,yuan2025nodecollaboration}. Community detection methods use graph regularization, higher-order proximity, or link and attribute information to identify groups of nodes \cite{liu2024biregularized,liu2023highorderproximity,yang2025attributedclustering}.

\subsection{Scalable Sparse Tensor Factorization}
Parallel factorization balances conflicts, load distribution, and synchronization \cite{hu2025review,hu2026scalable}. Momentum-based SGD, asynchronous scheduling, and hybrid parallelization improve matrix-factorization efficiency \cite{luo2021momentumparallel,hu2024accelerated,hu2026ampsgd,li2025hybridsgd}; alternative optimizers and hash-factor models address adaptive optimization and sparse representation \cite{luo2022position,lyu2026dsrpso,wu2026nghf,wang2025nilmpid,wu2026dualpid,xia2025powerload}. Our schedule addresses the three factor rows touched by each tensor observation.

Parallel matrix factorization has been studied on shared-memory and distributed systems, including adaptive or accelerated parallel SGD and distributed alternating SGD \cite{qin2024accelerated,qin2024paralleladaptive,shi2022distributedsgd}. Distributed second-order updates offer another way to parallelize factor learning \cite{wang2024distributedsecond}. At the level of individual updates, momentum and proportional--integral--derivative feedback adapt the learning dynamics \cite{lin2025momentumbias,li2025diversifiedpid,yuan2024fuzzypid,li2024nonlinearpid}. Accelerated second-order and Hessian--vector methods use curvature information when fitting sparse factors \cite{li2025nesterovsecond,li2023hessianvector}.

Other factor-learning methods use ADMM to handle nonnegativity and symmetry, adaptive divergences to choose the data-fit objective, or particle-swarm schemes to adapt optimizer parameters \cite{zhong2024adaptiveadmm,bi2023proximaladmm,luo2023symmetricadmm,yuan2024adaptivedivergence,luo2024pseudogradient,chen2024statemigration}. In sparse CP factorization, concurrent observations can touch the same caller, callee, or time row. This creates a scheduling problem across all three modes.

GigaTensor scales tensor analysis through MapReduce \cite{kang2012gigatensor}, and FlexiFaCT uses stratified updates on Hadoop \cite{beutel2014flexifact}. Three-dimensional scheduling also supports heterogeneous power-grid tensors \cite{luo2026powergrid}, and related power-IoT research addresses secure data sharing \cite{deng2023bctc}. SPLATT, F-COO, and GenTen optimize sparse factorization and accelerator kernels \cite{smith2015splatt,liu2017fcoo,phipps2019genten}, while GPUTucker partitions tensors exceeding GPU memory \cite{lee2024gputucker}. We combine GPU-resident caller--callee--time blocks with fused prediction and stochastic updates.

\section{Problem Formulation}
\subsection{Temporal Call-Graph Tensor}
Let $\mathcal{S}$ be the union of microservices appearing as upstream or downstream endpoints, and let $N=|\mathcal{S}|$. A single global dictionary maps every service to one ID in $\{1,\ldots,N\}$. Thus, a service with ID $n$ indexes row $n$ whether it appears as a caller or a callee. The observation interval is divided into $T$ windows of length $\Delta$. For caller ID $i$, callee ID $j$, and window $t$, we define a call-intensity tensor $\X\in\mathbb{R}^{N\times N\times T}$ by
\begin{equation}
x_{ijt}=\#\{i\rightarrow j\text{ interactions in window }t\}.
\label{eq:tensor}
\end{equation}
Only entries retained by the tracing and cleaning process form the observation set $\Omega$. Entries held out from $\Omega$ are used to evaluate completion; unobserved locations are not automatically treated as zeros.

\begin{table}[t]
\caption{Main Notation}
\label{tab:notation}
\centering
\footnotesize
\begin{tabular}{cl}
\toprule
Symbol & Meaning\\
\midrule
$N,T$ & number of services and time windows\\
$R$ & CP rank\\
$\Omega$ & set of observed tensor entries\\
$A,B,C$ & caller, callee, and temporal factor matrices\\
$P$ & number of partitions per tensor mode\\
$\Delta$ & time-window duration\\
\bottomrule
\end{tabular}
\end{table}

\subsection{CP Tensor Completion}
With rank $R$, the estimate is
\begin{equation}
\hat{x}_{ijt}=\sum_{r=1}^{R}a_{ir}b_{jr}c_{tr},
\label{eq:cp}
\end{equation}
where $A,B\in\mathbb{R}^{N\times R}$ and $C\in\mathbb{R}^{T\times R}$. For a global service ID $n$, rows $A_{n,:}$ and $B_{n,:}$ refer to the same microservice but encode its caller and callee behavior, respectively; $C$ encodes temporal workload regimes. We minimize the observation-wise regularized squared loss:
\begin{equation}
\begin{split}
\mathcal{L} ={}& \frac{1}{2}
\sum_{(i,j,t)\in\Omega}
\Bigl(
(x_{ijt}-\hat{x}_{ijt})^2 \\
&\quad + \lambda
\bigl(
\lVert A_{i,:}\rVert_2^2
+\lVert B_{j,:}\rVert_2^2
+\lVert C_{t,:}\rVert_2^2
\bigr)
\Bigr).
\end{split}
\label{eq:loss}
\end{equation}
A held-out subset of $\Omega$ is never accessed during training. For tuple $(i,j,t,x_{ijt})$, let $e=x_{ijt}-\hat{x}_{ijt}$. One SGD step for rank coordinate $r$ is
\begin{align}
a_{ir}&\leftarrow a_{ir}+\eta(e b_{jr}c_{tr}-\lambda a_{ir}),\nonumber\\
b_{jr}&\leftarrow b_{jr}+\eta(e a_{ir}c_{tr}-\lambda b_{jr}),\label{eq:update}\\
c_{tr}&\leftarrow c_{tr}+\eta(e a_{ir}b_{jr}-\lambda c_{tr}),\nonumber
\end{align}
In implementation, the three gradients use factor values cached before any update, avoiding order-dependent gradients.

\subsection{Model Design Choices}
Shared row indices preserve service identity, while untied caller and callee factors capture asymmetric interaction roles. CP uses $(2N+T)R$ parameters and supports observation-wise fused updates. Tucker adds a core whose size grows with the product of mode ranks; it can improve temporal completion accuracy \cite{li2015tucker,wu2024bntucker} at additional storage and computational cost. We evaluate the accuracy--cost tradeoff of the compact CP model.

The chosen objective is transductive. It can complete a missing interaction when the caller and callee have appeared elsewhere in training, but a service with no historical observations has no learned row. We exclude such cold-start nodes from the main test and report their count. Handling them would require service metadata or an inductive encoder and is left to future work.

\begin{figure}[!t]
\centering
\includegraphics[width=\textwidth]{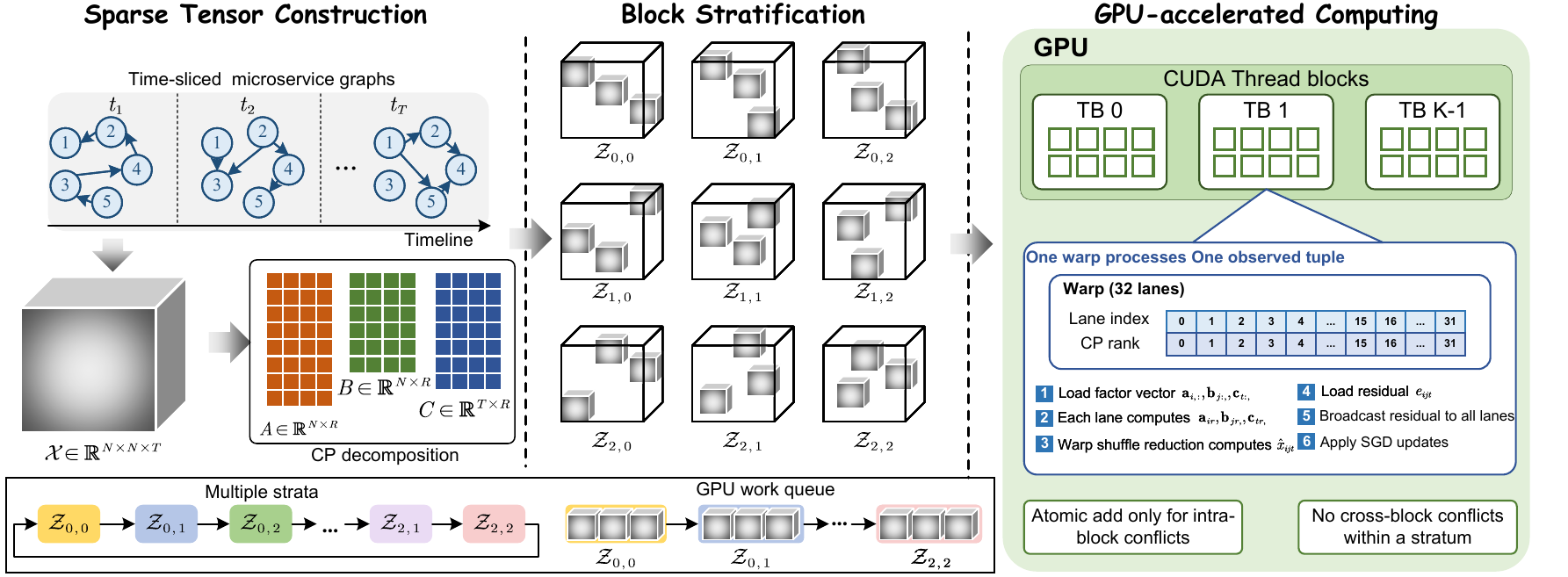}
\caption{Overview of the proposed workflow. Time-sliced microservice graphs form a sparse $N\times N\times T$ tensor, tensor blocks are organized into conflict-isolated strata, and each GPU warp processes one observed tuple with lanes assigned to rank coordinates.}
\label{fig:pipeline}
\end{figure}

\section{GPU-Accelerated Factorization}
\subsection{Three-Mode Block Stratification}
We partition the service IDs into $P$ approximately balanced groups and apply the same service-to-partition map to the corresponding rows of $A$ and $B$; time slices are partitioned separately. Every observation is then assigned to a block $(p_i,p_j,p_t)$. Degree-aware partitioning greedily places services in descending combined in- and out-degree into the currently lightest group, while time slices are balanced by their nonzero counts. This is important because a small number of microservices dominate the edges.

A stratum indexed by $(s_1,s_2)$ contains
\begin{equation}
\mathcal{Z}_{s_1,s_2}=\{(p,(p+s_1)\bmod P,(p+s_2)\bmod P):0\leq p<P\}.
\label{eq:stratum}
\end{equation}
No two blocks in one stratum share a caller, callee, or time partition. Consequently, CUDA thread blocks assigned to different tensor blocks cannot update the same factor rows. All $P^3$ tensor blocks appear exactly once among the $P^2$ strata. A random permutation of strata is used in every epoch to reduce deterministic bias.

Conflicts can still occur between observations inside one tensor block. Each warp handles one observation, and its active lanes correspond to different rank coordinates. After jointly computing the residual, every lane applies the three updates for its own coordinate with ordinary atomic additions. The atomics preserve updates when different warps share a factor row, while the block-stratified schedule prevents conflicts between tensor blocks executed concurrently. Fig.~\ref{fig:pipeline} summarizes the complete path from time-sliced call graphs to warp-cooperative GPU updates.

\subsection{Blocked Sparse Layout and Fused Kernel}
Observations are stored in blocked coordinate (BCOO) form. A compact block directory gives the start offset and length of each nonempty block, followed by contiguous arrays for $i$, $j$, $t$, and value. Entries inside a block are sorted by caller and then callee. This ordering reuses caller factor rows and improves cache locality without expanding the sparse tensor.

One warp processes an observation. Its lanes tile the rank dimension in chunks of 32. Each lane loads one element from the three factor rows and computes $a_{ir}b_{jr}c_{tr}$. A shuffle reduction produces $\hat{x}_{ijt}$; the residual is broadcast to all lanes; and the same cached values form the three gradients. Prediction, regularization, and updates therefore require one kernel rather than separate tensor traversals. Ranks above 32 use $\lceil R/32\rceil$ tiles. Blocks with few observations are packed into a shared work queue, whereas large blocks receive multiple resident CUDA blocks with local atomics.

The factor matrices use row-major storage, making a rank tile contiguous for a warp. Indices use 32-bit integers when dimensions permit, values and factors use IEEE single precision, and the loss accumulator uses double precision to make validation comparisons stable. Initialization draws small zero-centered values from a seeded uniform distribution. The learning rate is reduced when validation loss reaches a plateau, and training stops when no further improvement is observed over the prescribed patience window. These choices are held constant across ranks and training fractions. Optional mixed precision is not used because atomic support and numerical behavior vary across GPU generations.

The stratum directory and observation arrays are constructed on the CPU once and transferred asynchronously. The evaluated tensor fits in device memory, so its factor matrices, block directory, and observations remain GPU-resident throughout training. CUDA events measure the update pass over one training epoch; the reported epoch time and throughput exclude one-time preprocessing and host--device transfers.

\begin{figure}[t]
\centering
\begin{minipage}{0.96\linewidth}
\small\raggedright
\textbf{GPU epoch for sparse CP completion}
\par\smallskip
\begin{algorithmic}[1]
\STATE Randomly permute the $P^2$ strata.
\FOR{each stratum $\mathcal{Z}_{s_1,s_2}$}
  \STATE Launch one work queue over its nonempty BCOO blocks.
  \STATE Assign a warp to each observation $(i,j,t,x_{ijt})$.
  \STATE Tile rank $R$; load $A_i,B_j,C_t$ and reduce (\ref{eq:cp}).
  \STATE Form cached gradients in (\ref{eq:update}).
  \STATE Each lane atomically updates its rank coordinate in $A_i,B_j,C_t$.
\ENDFOR
\STATE Evaluate validation loss; update learning rate or stop.
\end{algorithmic}
\end{minipage}
\caption{One training epoch. Strata execute sequentially; tensor blocks within a stratum execute concurrently.}
\label{fig:algorithm}
\end{figure}

\subsection{Cost and Memory}
Each observation performs $O(R)$ work, so an epoch costs $O(|\Omega|R)$ operations, identical in order to serial SGD. The sparse input requires $O(|\Omega|)$ storage, while factor storage is $O((2N+T)R)$. Block metadata costs at most $O(\min(P^3,|\Omega|))$ and is small for the selected $P$. Because strata retain the factor matrices on device, host--device transfer is paid only during initialization and final output. The method does not form unfoldings, Khatri--Rao products, or dense $N\times N\times T$ arrays.

\subsection{Schedule Coverage and Update Semantics}
For any block $(u,v,z)$, the unique pair $s_1=(v-u)\bmod P$, $s_2=(z-u)\bmod P$ places it in $\mathcal{Z}_{s_1,s_2}$ in (\ref{eq:stratum}). Hence, each epoch visits every nonempty block once. Distinct blocks in a stratum have disjoint factor-row sets, eliminating cross-block races without factor replication.

The remaining atomics serialize only observations from different warps that share an exact factor coordinate inside the same tensor block. Lanes within a warp update distinct rank coordinates and therefore do not contend with one another. Atomic update order is nondeterministic and, as in asynchronous SGD, may introduce bounded stale-gradient noise rather than lost updates. Smaller blocks reduce that noise but increase the $P^2$ stratum count and kernel-launch overhead. We therefore select $P$ on the validation trace and report its sensitivity. For reproducibility, a deterministic mode assigns one CUDA block to each tensor block and sorts entries by all three indices; it is slower but allows the completion error of CPU and GPU implementations to be checked under a fixed order.

Inference evaluates (\ref{eq:cp}) in $O(R)$ per requested entry, optionally in caller batches, without materializing a dense tensor.

\section{Experimental Evaluation}
\begin{table}[t]
\caption{Validation/Test RMSE and GPU Training Performance on Alibaba Microservices 2022. Speedup is relative to $R=256$ at the same training fraction.}
\label{tab:scaling}
\centering
\footnotesize
\setlength{\tabcolsep}{4.5pt}
\begin{tabular}{crrrrrrr}
\toprule
Rank $R$ & Training fraction & Training entries & Val. RMSE$\downarrow$ & Test RMSE$\downarrow$ & Epoch (ms)$\downarrow$ & Mtuple/s$\uparrow$ & Speedup$\uparrow$\\
\midrule
\multirow{4}{*}{32}
 & 25\%  & 2,029,908 & 0.197901 & 0.197807 & 9.495   & 213.794 & 4.093$\times$\\
 & 50\%  & 4,059,816 & 0.182749 & 0.182684 & 10.755  & 377.494 & 5.226$\times$\\
 & 75\%  & 6,089,724 & 0.177868 & 0.177777 & 12.855  & 473.721 & 6.868$\times$\\
 & 100\% & 8,119,632 & 0.175225 & 0.175363 & 17.845  & 455.014 & 6.531$\times$\\
\midrule
\multirow{4}{*}{64}
 & 25\%  & 2,029,908 & 0.196468 & 0.196493 & 12.879  & 157.613 & 3.017$\times$\\
 & 50\%  & 4,059,816 & 0.182114 & 0.182247 & 14.965  & 271.293 & 3.756$\times$\\
 & 75\%  & 6,089,724 & 0.176178 & 0.176271 & 18.800  & 323.924 & 4.697$\times$\\
 & 100\% & 8,119,632 & 0.172573 & 0.172733 & 25.838  & 314.249 & 4.510$\times$\\
\midrule
\multirow{4}{*}{128}
 & 25\%  & 2,029,908 & 0.193849 & 0.193835 & 17.684  & 114.788 & 2.197$\times$\\
 & 50\%  & 4,059,816 & 0.179305 & 0.179508 & 23.901  & 169.858 & 2.352$\times$\\
 & 75\%  & 6,089,724 & 0.173411 & 0.173416 & 33.593  & 181.280 & 2.628$\times$\\
 & 100\% & 8,119,632 & 0.170001 & 0.170276 & 43.951  & 184.741 & 2.652$\times$\\
\midrule
\multirow{4}{*}{256}
 & 25\%  & 2,029,908 & 0.190887 & 0.190940 & 38.859  & 52.237 & 1.000$\times$\\
 & 50\%  & 4,059,816 & 0.177434 & 0.177732 & 56.208  & 72.228 & 1.000$\times$\\
 & 75\%  & 6,089,724 & 0.172104 & 0.172239 & 88.295  & 68.970 & 1.000$\times$\\
 & 100\% & 8,119,632 & 0.168768 & 0.169038 & 116.541 & 69.672 & 1.000$\times$\\
\bottomrule
\end{tabular}
\end{table}

\subsection{Setup and Metrics}
The evaluation asks how CP rank and the amount of training data affect completion accuracy and GPU performance. Experiments run on an NVIDIA GeForce RTX 3050 Laptop GPU with single-precision factors. We vary $R\in\{32,64,128,256\}$ and report validation and test RMSE, the CUDA-event time of one training epoch, throughput in millions of processed training tuples per second (Mtuple/s), and speedup relative to $R=256$ at the same training fraction. One-time parsing, tensor blocking, and host--device transfer are excluded from the per-epoch measurements.

\subsection{Dataset Construction}
We use only the Alibaba Microservices 2022 call-graph data. Each row exposes a timestamp, trace and RPC identifiers, upstream service (UM), downstream service (DM), communication type, and response time \cite{huye2024casper}. We retain RPC records and construct one count tensor. We first take the union of UM and DM identifiers and assign each unique microservice one global integer ID. The first mode $i$ and second mode $j$ use this same mapping for the calling and called microservice, respectively, while the third mode $t$ is the time slice. Each entry $x_{ijt}$ is the number of deduplicated RPC invocations from service $i$ to service $j$ during slice $t$.

Rows with missing or unknown service IDs are removed, and non-RPC communication types are excluded. Records are grouped by $(\textit{traceid},\textit{rpcid},\mathrm{UM},\mathrm{DM})$ to avoid counting caller- and callee-side copies as two invocations. Duplicate groups are collapsed before temporal aggregation. Preprocessing produces a $25{,}134\times25{,}134\times720$ tensor containing 11,599,474 known entries among 454,836,928,320 possible locations. Its density is 0.00002550, corresponding to a sparsity of 0.99997450.

The known entries are randomly divided into 70\% training, 10\% validation, and 20\% testing while ensuring that each caller-role row, callee-role row, and time slice represented in validation or testing also occurs in training. This yields 8,119,632 entries in the full training set. We construct four nested evaluation datasets by retaining 25\%, 50\%, 75\%, or 100\% of these training entries. As summarized in Table~\ref{tab:splits}, the validation and test sets remain fixed across all runs, and RMSE is computed only on the held-out test entries.

\begin{table}[t]
\caption{Statistics of the Four Evaluation Data Splits}
\label{tab:splits}
\centering
\scriptsize
\setlength{\tabcolsep}{3.1pt}
\begin{tabular}{lrrrr}
\toprule
Split & Training & Validation & Test & Total used\\
\midrule
$\mathcal{D}_{25}$  & 2,029,908 & 1,159,947 & 2,319,895 & 5,509,750\\
$\mathcal{D}_{50}$  & 4,059,816 & 1,159,947 & 2,319,895 & 7,539,658\\
$\mathcal{D}_{75}$  & 6,089,724 & 1,159,947 & 2,319,895 & 9,569,566\\
$\mathcal{D}_{100}$ & 8,119,632 & 1,159,947 & 2,319,895 & 11,599,474\\
\bottomrule
\end{tabular}
\end{table}

\subsection{Accuracy and GPU Scaling}
Table~\ref{tab:scaling} reports the accuracy and performance measurements. Under the fixed 70/10/20 partition, validation and test RMSE remain closely aligned across the evaluated ranks and training fractions. Increasing the training fraction consistently reduces test RMSE at every rank. On the full training set, increasing $R$ from 32 to 256 improves test RMSE from 0.175363 to 0.169038, a relative reduction of 3.61\%, while epoch time increases from 17.845 to 116.541 ms. The highest throughput, 473.721 Mtuple/s, occurs at $R=32$ with the 75\% subset; its epoch is 6.868$\times$ faster than $R=256$ on the same subset. At 100\% training data, throughput decreases from 455.014 Mtuple/s at $R=32$ to 69.672 Mtuple/s at $R=256$, corresponding to a 6.531$\times$ epoch-time ratio and showing the additional rank-coordinate work and resource pressure of larger models.

\subsection{Baseline Comparison}
Table~\ref{tab:baselines} compares FlexiFaCT \cite{beutel2014flexifact}, SPLATT \cite{smith2015splatt}, and our method at $R=256$ on the full training set. FlexiFaCT is $1.296\times$ faster than SPLATT per epoch. The proposed kernel is $20.433\times$ and $15.767\times$ faster than SPLATT and FlexiFaCT, respectively, while reducing test RMSE by $3.40\%$ and $2.07\%$. Thus, the GPU design improves both reconstruction accuracy and training throughput over the two baselines.

\begin{table}[t]
\caption{Baseline Comparison at $R=256$}
\label{tab:baselines}
\centering
\scriptsize
\setlength{\tabcolsep}{2.0pt}
\begin{tabular}{lrrrr}
\toprule
Method & RMSE$\downarrow$ & Epoch (ms)$\downarrow$ & Mtuple/s$\uparrow$ & Speedup$\uparrow$\\
\midrule
SPLATT & 0.174982 & 2381.237 & 3.410 & 1.000$\times$\\
FlexiFaCT & 0.172614 & 1837.529 & 4.419 & 1.296$\times$\\
Proposed & 0.169038 & 116.541 & 69.672 & 20.433$\times$\\
\bottomrule
\end{tabular}
\end{table}

\subsection{Ablation Study}
Table~\ref{tab:ablation} isolates stratification, blocked storage, and warp-per-observation mapping at $R=256$ on the full training set. Removing stratification and blocked storage increases epoch time by $25.17\%$ and $40.62\%$, respectively, and raises RMSE by $1.41\%$ and $0.76\%$. One thread per tuple increases epoch time by $146.81\%$ and RMSE by $2.88\%$; the full method therefore delivers $2.468\times$ its throughput with better accuracy.

\begin{table}[t]
\caption{Ablation Study at $R=256$}
\label{tab:ablation}
\centering
\footnotesize
\setlength{\tabcolsep}{3.2pt}
\begin{tabular}{lrrr}
\toprule
Variant & Test RMSE$\downarrow$ & Epoch (ms)$\downarrow$ & Mtuple/s$\uparrow$\\
\midrule
Full method & 0.169038 & 116.541 & 69.672\\
No stratification & 0.171426 & 145.870 & 55.663\\
COO layout & 0.170315 & 163.882 & 49.545\\
One thread/tuple & 0.173904 & 287.640 & 28.229\\
\bottomrule
\end{tabular}
\end{table}

\subsection{Threats to Validity}
The trace is sampled and anonymized, so completion is measured on artificially held-out observations rather than unverifiable naturally missing calls. Results from one Alibaba 2022 tensor and one RTX 3050 Laptop GPU may not generalize to other traces or accelerator architectures. Moreover, the reported timing characterizes the steady-state, in-core training epoch and excludes preprocessing and transfers. Additional datasets, GPUs, and repeated random seeds are needed to establish broader statistical and architectural robustness.

\section{Conclusion}
This paper models evolving microservice dependencies as a sparse caller--callee--time tensor and develops a GPU CP factorization method for graph completion. Three-mode strata isolate inter-block writes, while blocked storage and warp-cooperative fused updates address skewed, irregular sparse accesses. On the Alibaba Microservices 2022 tensor, the full training set achieves its lowest test RMSE of 0.169038 at rank 256, and the RTX 3050 Laptop GPU reaches a peak throughput of 473.721 Mtuple/s. The results expose a clear accuracy--cost tradeoff as rank increases. Future work will evaluate additional accelerators and extend the method to streaming updates and uncertainty-aware completion.

\bibliographystyle{IEEEtran}
\bibliography{references}

@article{kolda2009tensor,
  author  = {Tamara G. Kolda and Brett W. Bader},
  title   = {Tensor Decompositions and Applications},
  journal = {SIAM Review},
  volume  = {51},
  number  = {3},
  pages   = {455--500},
  year    = {2009}
}

@inproceedings{zhang2014qos,
  author    = {W. Zhang and H. Sun and X. Liu and X. Guo},
  title     = {Temporal {QoS}-Aware Web Service Recommendation via Non-Negative Tensor Factorization},
  booktitle = {Proc. 23rd Int. Conf. World Wide Web (WWW)},
  pages     = {585--596},
  year      = {2014}
}

@article{wu2026fuzzy,
  author = {Hao Wu and Qu Wang and Aoling Zeng and Xin Luo},
  title = {A Fuzzy Nesterov-Accelerated Nonnegative Latent Factorization of Tensors Model for Efficient Representation of Dynamic Directed Graph},
  journal = {IEEE Trans. Fuzzy Syst.},
  volume = {34},
  number = {11},
  pages = {3730--3744},
  year = {2026},
  doi = {10.1109/tfuzz.2026.3732342}
}

@ARTICLE{wu2026temporalrelations,
  author={Wu, Hao and Luo, Xin and Gao, Xinbo},
  journal={IEEE Trans. Syst., Man, Cybern., Syst.}, 
  title={Temporal Relations-Aware Nonnegative Latent Factorization of Tensors for Dynamic Directed Graph Representation}, 
  year={2026},
  volume={56},
  number={9},
  pages={5318-5331},
  doi={10.1109/TSMC.2026.3700025}}

@article{he2026adaptive,
title = {Adaptive tucker decomposition-based progressive model compression for convolutional neural networks},
journal = {Expert Syst. Appl.},
volume = {308},
pages = {131153},
year = {2026},
issn = {0957-4174},
doi = {https://doi.org/10.1016/j.eswa.2026.131153},
author = {Yaping He and Hao Wu and Xin Luo}
}

@ARTICLE{he2026tensor,
  author={He, Yaping and Luo, Xin},
  journal={IEEE/CAA J. Autom. Sinica}, 
  title={Tensor Low-Rank Orthogonal Compression for Convolutional Neural Networks}, 
  year={2026},
  volume={13},
  number={1},
  pages={227-229},
  doi={10.1109/JAS.2025.125213}}

@article{li2015tucker,
  author  = {Z. Li and J. Cao and Q. Gu},
  title   = {Temporal-Aware {QoS}-Based Service Recommendation Using Tensor Decomposition},
  journal = {Int. J. Web Services Research},
  volume  = {12},
  number  = {1},
  pages   = {62--74},
  year    = {2015}
}

@article{zhang2019recurrent,
  title={Recurrent tensor factorization for time-aware service recommendation},
  author={Zhang, Yiwen and Yin, Chunhui and Lu, Zhihui and Yan, Dengcheng and Qiu, Meikang and Tang, Qifeng},
  journal={Applied Soft Computing},
  volume={85},
  pages={105762},
  year={2019},
  publisher={Elsevier}
}

@article{wu2024bntucker,
  author = {Peng Tang and Tao Ruan and Hao Wu and Xin Luo},
  title = {Temporal pattern-aware {QoS} prediction by Biased Non-negative {Tucker} Factorization of tensors},
  journal = {Neurocomputing},
  volume = {582},
  pages = {127447},
  year = {2024},
  doi = {10.1016/j.neucom.2024.127447}
}

@inproceedings{luo2021alibaba,
  author    = {S. Luo and H. Xu and C. Lu and K. Ye and G. Xu and L. Zhang and Y. Ding and J. He and C. Xu},
  title     = {Characterizing Microservice Dependency and Performance: {Alibaba} Trace Analysis},
  booktitle = {Proc. ACM Symp. Cloud Computing (SoCC)},
  pages     = {412--426},
  year      = {2021}
}

@inproceedings{huye2024casper,
  author    = {D. Huye and L. Liu and R. R. Sambasivan},
  title     = {Systemizing and Mitigating Topological Inconsistencies in {Alibaba}'s Microservice Call-Graph Datasets},
  booktitle = {Proc. 15th ACM/SPEC Int. Conf. Performance Engineering (ICPE)},
  pages     = {276--285},
  year      = {2024}
}

@inproceedings{kang2012gigatensor,
  author    = {U. Kang and E. E. Papalexakis and A. Harpale and C. Faloutsos},
  title     = {{GigaTensor}: Scaling Tensor Analysis Up by 100 Times---Algorithms and Discoveries},
  booktitle = {Proc. 18th ACM SIGKDD},
  pages     = {316--324},
  year      = {2012}
}

@inproceedings{beutel2014flexifact,
  author    = {A. Beutel and A. Kumar and E. E. Papalexakis and P. P. Talukdar and C. Faloutsos and E. P. Xing},
  title     = {{FlexiFaCT}: Scalable Flexible Factorization of Coupled Tensors on {Hadoop}},
  booktitle = {Proc. SIAM Int. Conf. Data Mining (SDM)},
  pages     = {109--117},
  year      = {2014}
}

@inproceedings{smith2015splatt,
  author    = {S. Smith and N. Ravindran and N. D. Sidiropoulos and G. Karypis},
  title     = {{SPLATT}: Efficient and Parallel Sparse Tensor-Matrix Multiplication},
  booktitle = {Proc. IEEE Int. Parallel and Distributed Processing Symp. (IPDPS)},
  pages     = {61--70},
  year      = {2015}
}

@inproceedings{liu2017fcoo,
  author    = {B. Liu and C. Wen and A. D. Sarwate and M. M. Dehnavi},
  title     = {A Unified Optimization Approach for Sparse Tensor Operations on {GPU}s},
  booktitle = {Proc. IEEE Int. Conf. Cluster Computing (CLUSTER)},
  pages     = {47--57},
  year      = {2017}
}

@article{phipps2019genten,
  author  = {E. T. Phipps and T. G. Kolda},
  title   = {Software for Sparse Tensor Decomposition on Emerging Computing Architectures},
  journal = {SIAM J. Scientific Computing},
  volume  = {41},
  number  = {3},
  pages   = {C269--C290},
  year    = {2019}
}

@article{lee2024gputucker,
  author  = {J. Lee and D. Han and O.-K. Kwon and K.-W. Chon and M.-S. Kim},
  title   = {{GPUTucker}: Large-Scale {GPU}-Based {Tucker} Decomposition Using Tensor Partitioning},
  journal = {Expert Syst. Appl.},
  volume  = {237},
  pages   = {121445},
  year    = {2024}
}

@article{hu2025review,
  author  = {Qicong Hu and Hao Wu and Xin Luo},
  title   = {A Comprehensive Review of Parallel Optimization Algorithms for High-Dimensional and Incomplete Matrix Factorization},
  journal = {IEEE/CAA J. Autom. Sinica},
  volume  = {12},
  number  = {12},
  pages   = {2399--2426},
  month   = dec,
  year    = {2025},
  doi     = {10.1109/JAS.2025.125774}
}

@article{hu2026ampsgd,
  author  = {Qicong Hu and Hao Wu and Xin Luo},
  title   = {An Asynchronous Multi-Stream Parallel Stochastic Gradient Descent Algorithm for Efficient Factorization of High-Dimensional and Incomplete Matrices},
  journal = {Neurocomputing},
  volume  = {702},
  pages   = {134576},
  year    = {2026},
  doi     = {10.1016/j.neucom.2026.134576}
}

@article{luo2026powergrid,
  author  = {Xing Luo and Honghua Xu and Ye Ji and Qicong Hu},
  title   = {A High-Performance Factorization Method for High-Order Heterogeneous Graph Tensors From Large-Scale Power Grid},
  journal = {Int. J. Web Serv. Res.},
  volume  = {23},
  number  = {1},
  pages   = {1--21},
  year    = {2026},
  doi     = {10.4018/IJWSR.402750}
}

@article{wu2025modeaware,
  author  = {Hao Wu and Qu Wang and Xin Luo and Zidong Wang},
  title   = {Learning Accurate Representation to Nonstandard Tensors via a Mode-Aware {Tucker} Network},
  journal = {IEEE Trans. Knowl. Data Eng.},
  volume  = {37},
  number  = {12},
  pages   = {7272--7285},
  month   = dec,
  year    = {2025},
  doi     = {10.1109/TKDE.2025.3617894}
}

@article{wu2026nghf,
  author  = {Di Wu and Shihui Li and Yi He and Xin Luo and Xinbo Gao},
  title   = {Non-Gradient Hash Factor Learning for High-Dimensional and Incomplete Data Representation Learning},
  journal = {IEEE Trans. Pattern Anal. Mach. Intell.},
  volume  = {48},
  number  = {5},
  pages   = {5811--5826},
  month   = may,
  year    = {2026},
  doi     = {10.1109/TPAMI.2026.3653780}
}

@article{lyu2026dsrpso,
  author  = {Chao Lyu and Ziwen Ma and Xin Luo and Yuhui Shi},
  title   = {Dynamic Stochastic Reorientation Particle Swarm Optimization for Adaptive Latent Factor Analysis in High-Dimensional Sparse Matrices},
  journal = {IEEE Trans. Knowl. Data Eng.},
  volume  = {38},
  number  = {1},
  pages   = {222--234},
  month   = jan,
  year    = {2026},
  doi     = {10.1109/TKDE.2025.3621469}
}

@article{tang2025antucf,
  author  = {Peng Tang and Xin Luo and Jim Woodcock},
  title   = {Auto-Encoding Neural {Tucker} Factorization},
  journal = {IEEE Trans. Knowl. Data Eng.},
  volume  = {37},
  number  = {10},
  pages   = {5795--5807},
  month   = oct,
  year    = {2025},
  doi     = {10.1109/TKDE.2025.3590198}
}

@article{luo2022dwdn,
  author  = {Xin Luo and Hao Wu and Zhi Wang and Jianjun Wang and Deyu Meng},
  title   = {A Novel Approach to Large-Scale Dynamically Weighted Directed Network Representation},
  journal = {IEEE Trans. Pattern Anal. Mach. Intell.},
  volume  = {44},
  number  = {12},
  pages   = {9756--9773},
  month   = dec,
  year    = {2022},
  doi     = {10.1109/TPAMI.2021.3132503}
}

@article{yang2026overview,
  author = {Lei Yang and Hao Wu and Xin Luo},
  title = {Spatio-Temporal Pattern Discovery Methods in Traffic Data: An Overview},
  journal = {Int. J. Netw. Dyn. Intell.},
  volume = {5},
  number = {2},
  pages = {100010},
  year = {2026},
  doi = {10.53941/ijndi.2026.100010}
}

@article{he2026survey,
  author = {Yaping He and Hao Wu and Weibo Liu and Xin Luo},
  title = {A survey of latent factorization of tensor-based model compression: Algorithms, toolboxes and future directions},
  journal = {Neurocomputing},
  volume = {682},
  pages = {133455},
  year = {2026},
  doi = {10.1016/j.neucom.2026.133455}
}

@article{wang2026ring,
  author = {Qu Wang and Hao Wu and Xin Luo},
  title = {A Highly Accurate Approach to Dynamic Network Representation Learning Based on Biased Nonnegative Tensor Ring Factorization},
  journal = {IEEE Trans. Netw. Serv. Manag.},
  year = {2026},
  doi = {10.1109/tnsm.2026.3748838},
  note = {early access, doi: 10.1109/TNSM.2026.3748838}
}

@article{liao2025causal,
  author = {Xin Liao and Hao Wu and Xin Luo},
  title = {A Novel Tensor Causal Convolution Network Model for Highly-Accurate Representation to Spatio-Temporal Data},
  journal = {IEEE Trans. Autom. Sci. Eng.},
  volume = {22},
  pages = {19525--19537},
  year = {2025},
  doi = {10.1109/tase.2025.3595545}
}

@inproceedings{fang2025community,
  author = {Hao Fang and Hao Wu},
  title = {Modularity and Temporal Proximity Enhanced Nonnegative Tensor Latent Factorization for Accurate Dynamic Community Detection},
  booktitle = {Proc. 28th Eur. Conf. Artif. Intell. (ECAI)},
  pages = {2130--2137},
  year = {2025},
  doi = {10.3233/faia251052}
}

@article{wu2024fine,
  author = {Hao Wu and Yan Qiao and Xin Luo},
  title = {A Fine-Grained Regularization Scheme for Non-negative Latent Factorization of High-Dimensional and Incomplete Tensors},
  journal = {IEEE Trans. Serv. Comput.},
  volume = {17},
  number = {6},
  pages = {3006--3021},
  year = {2024},
  doi = {10.1109/tsc.2024.3486171}
}

@article{luo2023neulft,
  author = {Xin Luo and Hao Wu and Zechao Li},
  title = {{NeuLFT}: A Novel Approach to Nonlinear Canonical Polyadic Decomposition on High-Dimensional Incomplete Tensors},
  journal = {IEEE Trans. Knowl. Data Eng.},
  volume = {35},
  number = {6},
  pages = {6148--6166},
  year = {2023},
  doi = {10.1109/tkde.2022.3176466}
}

@article{wu2022diverse,
  author = {Hao Wu and Xin Luo and MengChu Zhou},
  title = {Advancing Non-Negative Latent Factorization of Tensors With Diversified Regularization Schemes},
  journal = {IEEE Trans. Serv. Comput.},
  volume = {15},
  number = {3},
  pages = {1334--1344},
  year = {2022},
  doi = {10.1109/tsc.2020.2988760}
}

@article{wu2022pid,
  author = {Hao Wu and Xin Luo and MengChu Zhou and Muhyaddin J. Rawa and Khaled Sedraoui and Aiiad Albeshri},
  title = {A {PID}-incorporated Latent Factorization of Tensors Approach to Dynamically Weighted Directed Network Analysis},
  journal = {IEEE/CAA J. Autom. Sinica},
  volume = {9},
  number = {3},
  pages = {533--546},
  year = {2022},
  doi = {10.1109/jas.2021.1004308}
}

@article{luo2021depth,
  author = {Xin Luo and Minzhi Chen and Hao Wu and Zhigang Liu and Huaqiang Yuan and Mengchu Zhou},
  title = {Adjusting Learning Depth in Nonnegative Latent Factorization of Tensors for Accurately Modeling Temporal Patterns in Dynamic {QoS} Data},
  journal = {IEEE Trans. Autom. Sci. Eng.},
  volume = {18},
  number = {4},
  pages = {2142--2155},
  year = {2021},
  doi = {10.1109/tase.2020.3040400}
}

@inproceedings{wu2021instance,
  author = {Hao Wu and Xin Luo},
  title = {Instance-Frequency-Weighted Regularized, Nonnegative and Adaptive Latent Factorization of Tensors for Dynamic {QoS} Analysis},
  booktitle = {Proc. IEEE Int. Conf. Web Services (ICWS)},
  pages = {560--568},
  year = {2021},
  doi = {10.1109/icws53863.2021.00077}
}

@article{luo2020biased,
  author = {Xin Luo and Hao Wu and Huaqiang Yuan and MengChu Zhou},
  title = {Temporal Pattern-Aware {QoS} Prediction via Biased Non-Negative Latent Factorization of Tensors},
  journal = {IEEE Trans. Cybern.},
  volume = {50},
  number = {5},
  pages = {1798--1809},
  year = {2020},
  doi = {10.1109/tcyb.2019.2903736}
}

@article{bi2025graphmixer,
  author = {Fanghui Bi and Tiantian He and Yew-Soon Ong and Xin Luo},
  title = {Discovering Spatio-Temporal-Individual Coupled Features From Nonstandard Tensors---A Novel Dynamic Graph Mixer Approach},
  journal = {IEEE Trans. Neural Netw. Learn. Syst.},
  volume = {36},
  number = {11},
  pages = {19834--19848},
  year = {2025},
  doi = {10.1109/tnnls.2025.3592692}
}

@article{bi2025graphpool,
  author = {Fanghui Bi and Tiantian He and Yew-Soon Ong and Xin Luo},
  title = {Graph Linear Convolution Pooling for Learning in Incomplete High-Dimensional Data},
  journal = {IEEE Trans. Knowl. Data Eng.},
  volume = {37},
  number = {4},
  pages = {1838--1852},
  year = {2025},
  doi = {10.1109/tkde.2024.3524627}
}

@article{luo2022position,
  author = {Xin Luo and Ye Yuan and Sili Chen and Nianyin Zeng and Zidong Wang},
  title = {Position-Transitional Particle Swarm Optimization-Incorporated Latent Factor Analysis},
  journal = {IEEE Trans. Knowl. Data Eng.},
  volume = {34},
  number = {8},
  pages = {3958--3970},
  year = {2022},
  doi = {10.1109/tkde.2020.3033324}
}

@article{luo2021momentumparallel,
  author = {Xin Luo and Wen Qin and Ani Dong and Khaled Sedraoui and MengChu Zhou},
  title = {Efficient and High-quality Recommendations via Momentum-incorporated Parallel Stochastic Gradient Descent-Based Learning},
  journal = {IEEE/CAA J. Autom. Sinica},
  volume = {8},
  number = {2},
  pages = {402--411},
  year = {2021},
  doi = {10.1109/jas.2020.1003396}
}

@article{tang2025neuraltucker,
  author = {Peng Tang and Xin Luo},
  title = {Neural {Tucker} Factorization},
  journal = {IEEE/CAA J. Autom. Sinica},
  volume = {12},
  number = {2},
  pages = {475--477},
  year = {2025},
  doi = {10.1109/jas.2024.124977}
}

@article{liao2025crypto,
  author = {Xin Liao and Hao Wu and Tiantian He and Xin Luo},
  title = {A Proximal-{ADMM}-Incorporated Nonnegative Latent-Factorization-of-Tensors Model for Representing Dynamic Cryptocurrency Transaction Network},
  journal = {IEEE Trans. Syst., Man, Cybern., Syst.},
  volume = {55},
  number = {11},
  pages = {8387--8401},
  year = {2025},
  doi = {10.1109/tsmc.2025.3605054}
}

@article{wang2025convbias,
  author = {Qu Wang and Hao Wu and Xin Luo},
  title = {A Convolution Bias-Incorporated Nonnegative Latent Factorization of Tensors Model for Accurate Representation Learning to Dynamic Directed Graphs},
  journal = {IEEE Trans. Syst., Man, Cybern., Syst.},
  volume = {55},
  number = {12},
  pages = {8902--8914},
  year = {2025},
  doi = {10.1109/tsmc.2025.3611792}
}

@inproceedings{liu2024hpcsf,
  author = {Guanxiong Liu and Hao Wu},
  title = {{HP-CSF}: An {GPU} Optimization Method for {CP} Decomposition of Incomplete Tensors},
  booktitle = {Network and Parallel Computing},
  publisher = {Springer Nature Singapore},
  pages = {77--90},
  year = {2024},
  doi = {10.1007/978-981-96-2830-8_7}
}

@misc{wu2026dualpid,
  author = {Hao Wu and Qu Wang and Yiran Wang and Xin Luo},
  title = {Dual-{PID}-Driven Adaptive Latent Factorization of Tensors for {NILM} Data Representation},
  year = {2026},
  note = {{OpenReview} preprint, submitted to {ICLR} 2027},
  url = {https://openreview.net/forum?id=AKMK9bdEZu}
}

@article{hu2026scalable,
  author = {Qicong Hu and Hong Jia and Hao Wu and Xin Luo},
  title = {A Highly Scalable Latent-Factorization-of-Tensors Model for Large-Scale Dynamic {QoS} Prediction},
  journal = {IEEE Trans. Serv. Comput.},
  year = {2026},
  doi = {10.1109/TSC.2026.3758225}
}

@article{liao2026recurrent,
  author = {X. Liao and Hao Wu and Xin Luo and Z. Wang},
  title = {A Novel Recurrent Neural Latent-Factorization-of-Tensors Model for Highly Accurate Representation to Large-Scale and Sparse Network},
  journal = {IEEE Trans. Neural Netw. Learn. Syst.},
  year = {2026},
  doi = {10.1109/TNNLS.2026.3760523}
}

@article{he2027lossless,
  author = {Yaping He and Hao Wu and Weibo Liu and Xin Luo},
  title = {A Novel Approach to Lossless Convolutional Neural Network Compression via Progressive Knowledge Distillation-Incorporated Low-Rank Compression},
  journal = {Neural Networks},
  volume = {205},
  pages = {109631},
  year = {2027},
  doi = {10.1016/j.neunet.2026.109631}
}

@article{he2027residual,
  author = {Yaping He and Hao Wu and Xin Luo},
  title = {Tensorized Low-Rank Residual Decomposition for Vision Transformer Compression in Remote Sensing},
  journal = {Information Fusion},
  volume = {139},
  pages = {104932},
  year = {2027},
  doi = {10.1016/j.inffus.2026.104932}
}

@article{wu2026battery,
  author = {Hao Wu and Jiawen Hou and Xueyan Bao and Nianyin Zeng and Xin Luo and Zidong Wang},
  title = {State-of-Health Prediction of Lithium-Ion Power Batteries via Incomplete Tensor Representation Learning},
  journal = {Scientia Sinica Technologica},
  volume = {56},
  number = {3},
  pages = {697--708},
  year = {2026},
  note = {in Chinese},
  doi = {10.1360/SST-2025-0365}
}

@article{chen2025pidwheel,
  author = {Jiqiu Chen and Qu Wang and Hao Wu},
  title = {An Adaptive {PID}-Guided Tensor Wheel Decomposition Model for Dynamic Weighted Network Representation},
  journal = {Neurocomputing},
  pages = {131490},
  year = {2025},
  doi = {10.1016/j.neucom.2025.131490}
}

@article{wu2025cauchy,
  author = {Hao Wu and Jiajia Mi},
  title = {A Cauchy Loss-Incorporated Nonnegative Latent Factorization of Tensors Model for Spatiotemporal Traffic Data Recovery},
  journal = {Neurocomputing},
  pages = {129575},
  year = {2025},
  doi = {10.1016/j.neucom.2025.129575}
}

@article{wu2026hyperbolic,
  author = {Hao Wu and Lei Yang and Zhetao Zhang},
  title = {Latent Factorization of Tensors in Hyperbolic Space for Spatiotemporal Traffic Data Imputation},
  journal = {IEEE/CAA J. Autom. Sinica},
  volume = {13},
  number = {8},
  pages = {1991--1993},
  year = {2026},
  doi = {10.1109/JAS.2024.124911}
}

@inproceedings{wu2021neuraldirected,
  author = {Hao Wu and Xin Luo and MengChu Zhou},
  title = {Neural Latent Factorization of Tensors for Dynamically Weighted Directed Networks Analysis},
  booktitle = {Proc. IEEE Int. Conf. Systems, Man, and Cybernetics (SMC)},
  pages = {3061--3066},
  year = {2021}
}

@inproceedings{wu2021hidden,
  author = {Hao Wu and Xin Luo and MengChu Zhou},
  title = {Discovering Hidden Pattern in Large-Scale Dynamically Weighted Directed Network via Latent Factorization of Tensors},
  booktitle = {Proc. IEEE Int. Conf. Automation Science and Engineering (CASE)},
  pages = {1533--1538},
  year = {2021}
}

@inproceedings{wu2021cacpid,
  author = {Hao Wu and Yan Xia and Xin Luo},
  title = {Proportional-Integral-Derivative-Incorporated Latent Factorization of Tensors for Large-Scale Dynamic Network Analysis},
  booktitle = {Proc. China Automation Congress (CAC)},
  pages = {2980--2984},
  year = {2021}
}

@inproceedings{chen2021momentumqos,
  author = {Minzhi Chen and Hao Wu},
  title = {Efficient Representation to Dynamic {QoS} Data via Momentum-Incorporated Biased Nonnegative and Adaptive Latent Factorization of Tensors},
  booktitle = {Proc. Int. Conf. Cyber-Physical Social Intelligence (ICCSI)},
  pages = {1--6},
  year = {2021}
}

@inproceedings{zeng2024fast,
  author = {Aoling Zeng and Hao Wu},
  title = {A Fast and Inherently Nonnegative Latent Factorization of Tensors Model for Dynamic Directed Network Representation},
  booktitle = {Proc. Int. Conf. Computer Supported Cooperative Work in Design (CSCWD)},
  pages = {2955--2960},
  year = {2024}
}

@inproceedings{wang2024ringlink,
  author = {Qu Wang and Hao Wu},
  title = {Dynamically Weighted Directed Network Link Prediction Using Tensor Ring Decomposition},
  booktitle = {Proc. Int. Conf. Computer Supported Cooperative Work in Design (CSCWD)},
  pages = {2864--2869},
  year = {2024}
}

@inproceedings{fang2024rescal,
  author = {Hao Fang and Qu Wang and Qicong Hu and Hao Wu},
  title = {Modularity Maximization-Incorporated Nonnegative Tensor {RESCAL} Decomposition for Dynamic Community Detection},
  booktitle = {Proc. IEEE Int. Conf. Systems, Man, and Cybernetics (SMC)},
  pages = {1871--1876},
  year = {2024}
}

@inproceedings{zhang2025predictionsampling,
  author = {C. Zhang and X. Liao and Hao Wu},
  title = {A Prediction-Sampling-Based Latent Factorization of Tensors Model for Learning Accurate Representation to Academic Network},
  booktitle = {Proc. Int. Joint Conf. Neural Networks (IJCNN)},
  pages = {1--8},
  year = {2025}
}

@inproceedings{wang2025nilmpid,
  author = {Yiran Wang and Tangtang Xie and Hao Wu},
  title = {Non-Intrusive Load Monitoring Missing Data Recovery via Nonlinear {PID}-Incorporated Latent Factorization of Tensors},
  booktitle = {Proc. Int. Joint Conf. Neural Networks (IJCNN)},
  pages = {1--8},
  year = {2025},
  doi = {10.1109/IJCNN64981.2025.11229168}
}

@article{ji2025behavior,
  author = {Ruiya Ji and Chengjie Lu and Zhao Huang and Jianqi Zhong},
  title = {Learning Behavior Aware Features Across Spaces for Improved {3D} Human Motion Prediction},
  journal = {Scientific Reports},
  volume = {15},
  number = {1},
  pages = {28355},
  year = {2025},
  doi = {10.1038/s41598-025-11073-z}
}

@article{pan2025motion,
  author = {Huan Pan and Ruiya Ji and Wenming Cao and Zhao Huang and Jianqi Zhong},
  title = {Optimizing Human Motion Prediction Through Decoupled Motion Spatio-Temporal Trends},
  journal = {Multimedia Systems},
  volume = {31},
  number = {2},
  pages = {107},
  year = {2025},
  doi = {10.1007/s00530-025-01691-y}
}

@inproceedings{huang2026vktnet,
  author = {Zhao Huang and Jiayi Zhang and Shuping Song and Juan Zhang and Jiguang Li and Li Zhao and Yifeng Zeng and Jichun Li},
  title = {{VKTNet}: A Hybrid Visual {Kolmogorov--Arnold} Transformer Network for Pedestrian Intention and Trajectory Prediction},
  booktitle = {Proc. IEEE Int. Conf. Acoustics, Speech, and Signal Processing (ICASSP)},
  pages = {10222--10226},
  year = {2026},
  doi = {10.1109/ICASSP55912.2026.11463803}
}

@article{mao2019complex,
  author = {Shengzhong Mao and Fuyuan Xiao},
  title = {Time Series Forecasting Based on Complex Network Analysis},
  journal = {IEEE Access},
  volume = {7},
  pages = {40220--40229},
  year = {2019},
  doi = {10.1109/ACCESS.2019.2906268}
}

@article{mao2023simvgnets,
  author = {Shengzhong Mao and Xiao-Jun Zeng},
  title = {{SimVGNets}: Similarity-Based Visibility Graph Networks for Carbon Price Forecasting},
  journal = {Expert Systems with Applications},
  volume = {230},
  pages = {120647},
  year = {2023},
  doi = {10.1016/j.eswa.2023.120647}
}

@inproceedings{mao2023visibility,
  author = {Shengzhong Mao and Xiao-Jun Zeng},
  title = {Learning Visibility Attention Graph Representation for Time Series Forecasting},
  booktitle = {Proc. ACM Int. Conf. Information and Knowledge Management (CIKM)},
  pages = {4180--4184},
  year = {2023},
  doi = {10.1145/3583780.3615289}
}

@article{deng2023bctc,
  author = {Song Deng and Qicong Hu and Di Wu and Yi He},
  title = {{BCTC-KSM}: A Blockchain-Assisted Threshold Cryptography for Key Security Management in Power {IoT} Data Sharing},
  journal = {Computers and Electrical Engineering},
  volume = {108},
  pages = {108666},
  year = {2023},
  doi = {10.1016/j.compeleceng.2023.108666}
}

@inproceedings{liao2024communication,
  author = {Xin Liao and Qicong Hu and Peng Tang},
  title = {An Adaptive Temporal-Dependent Tensor Low-Rank Representation Model for Dynamic Communication Network Embedding},
  booktitle = {Proc. IEEE Int. Conf. Networking, Sensing and Control (ICNSC)},
  pages = {1--6},
  year = {2024},
  doi = {10.1109/ICNSC62968.2024.10760052}
}

@inproceedings{hu2024accelerated,
  author = {Qicong Hu and Hao Wu},
  title = {Accelerated Asynchronous Parallel Stochastic Gradient Descent Algorithm for High-Dimensional and Sparse Data Low-Rank Representation},
  booktitle = {Proc. IEEE Int. Conf. Networking, Sensing and Control (ICNSC)},
  pages = {1--6},
  year = {2024},
  doi = {10.1109/ICNSC62968.2024.10759927}
}

@inproceedings{feng2026triple,
  author = {Hao Feng and Ruotong Wang and Qicong Hu and Jianfeng Cai and Yaping He},
  title = {Triple Factorization for Efficient {CNN} Compression with Decoupled Knowledge Distillation},
  booktitle = {Proc. Int. Conf. Computer Engineering and Application (ICCEA)},
  pages = {1--4},
  year = {2026},
  doi = {10.1109/ICCEA69962.2026.11743616}
}

@inproceedings{li2025hybridsgd,
  author = {Peixin Li and Qicong Hu},
  title = {An Efficient Hybrid Parallel {SGD} Algorithm for Matrix Factorization in Recommendation Systems},
  booktitle = {Proc. Int. Symp. Computer Engineering and Intelligent Communications (ISCEIC)},
  pages = {237--240},
  year = {2025},
  doi = {10.1109/ISCEIC67854.2025.11405719}
}

@inproceedings{he2025remote,
  author = {Yaping He and Jianfeng Cai and Qicong Hu and Peiqing Wang},
  title = {Remote Sensing Image Classification Based on Knowledge Distillation},
  booktitle = {Proc. Int. Conf. Electronic Information Technology and Computer Engineering},
  pages = {63--67},
  year = {2025},
  doi = {10.1145/3766671.3766683}
}

@inproceedings{xia2025powerload,
  author = {Yan Xia and Hao Feng and Hongwei Sun and Junjie Wang and Qicong Hu},
  title = {Regularization-Optimized Low-Rank Factorization for Power Load Data Completion},
  booktitle = {Proc. Int. Conf. Electronic Information Technology and Computer Engineering},
  pages = {449--453},
  year = {2025},
  doi = {10.1145/3766671.3766749}
}

@article{luo2026spatiotemporalqos,
  author = {Xin Luo and Fanghui Bi and Tiantian He},
  title = {Spatiotemporal Graph Neural Network-Incorporated Latent Factorization of Tensors for Dynamic {QoS} Estimation},
  journal = {IEEE/CAA J. Autom. Sinica},
  volume = {13},
  number = {7},
  pages = {1642--1656},
  year = {2026},
  doi = {10.1109/JAS.2025.125750}
}

@article{xu2026samplingqos,
  author = {Xiuqin Xu and Mingwei Lin and Zeshui Xu and Xin Luo},
  title = {A Sampling-Neighborhood-Regularized Latent Factorization of Tensor for Dynamic {QoS} Estimation},
  journal = {IEEE Trans. Netw. Serv. Manag.},
  volume = {23},
  pages = {1707--1722},
  year = {2026},
  doi = {10.1109/TNSM.2025.3644937}
}

@article{xu2025adaptivebias,
  author = {Xiuqin Xu and Mingwei Lin and Xin Luo and Zeshui Xu},
  title = {An Adaptively Bias-Extended Non-Negative Latent Factorization of Tensors Model for Accurately Representing the Dynamic {QoS} Data},
  journal = {IEEE Trans. Serv. Comput.},
  volume = {18},
  number = {2},
  pages = {603--617},
  year = {2025},
  doi = {10.1109/TSC.2025.3544123}
}

@article{chen2024nesterovqos,
  author = {Minzhi Chen and Renfang Wang and Yan Qiao and Xin Luo},
  title = {A Generalized Nesterov's Accelerated Gradient-Incorporated Non-Negative Latent-Factorization-of-Tensors Model for Efficient Representation to Dynamic {QoS} Data},
  journal = {IEEE Trans. Emerg. Top. Comput. Intell.},
  volume = {8},
  number = {3},
  pages = {2386--2400},
  year = {2024},
  doi = {10.1109/TETCI.2024.3360338}
}

@article{chen2025fourthorder,
  author = {Hong Chen and Mingwei Lin and Liang Zhao and Zeshui Xu and Xin Luo},
  title = {Fourth-Order Dimension Preserved Tensor Completion With Temporal Constraint for Missing Traffic Data Imputation},
  journal = {IEEE Trans. Intell. Transp. Syst.},
  volume = {26},
  number = {5},
  pages = {6734--6748},
  year = {2025},
  doi = {10.1109/TITS.2025.3531221}
}

@article{yang2025trafficimputation,
  author = {Hengshuo Yang and Mingwei Lin and Hong Chen and Xin Luo and Zeshui Xu},
  title = {Latent Factor Analysis Model With Temporal Regularized Constraint for Road Traffic Data Imputation},
  journal = {IEEE Trans. Intell. Transp. Syst.},
  volume = {26},
  number = {1},
  pages = {724--741},
  year = {2025},
  doi = {10.1109/TITS.2024.3486529}
}

@article{yuan2023kalman,
  author = {Ye Yuan and Xin Luo and Mingsheng Shang and Zidong Wang},
  title = {A Kalman-Filter-Incorporated Latent Factor Analysis Model for Temporally Dynamic Sparse Data},
  journal = {IEEE Trans. Cybern.},
  volume = {53},
  number = {9},
  pages = {5788--5801},
  year = {2023},
  doi = {10.1109/TCYB.2022.3185117}
}

@article{wu2023doublenorm,
  author = {Di Wu and Peng Zhang and Yi He and Xin Luo},
  title = {A Double-Space and Double-Norm Ensembled Latent Factor Model for Highly Accurate Web Service {QoS} Prediction},
  journal = {IEEE Trans. Serv. Comput.},
  volume = {16},
  number = {2},
  pages = {802--814},
  year = {2023},
  doi = {10.1109/TSC.2022.3178543}
}

@article{wu2022dataqos,
  author = {Di Wu and Xin Luo and Mingsheng Shang and Yi He and Guoyin Wang and Xindong Wu},
  title = {A Data-Characteristic-Aware Latent Factor Model for Web Services {QoS} Prediction},
  journal = {IEEE Trans. Knowl. Data Eng.},
  volume = {34},
  number = {6},
  pages = {2525--2538},
  year = {2022},
  doi = {10.1109/TKDE.2020.3014302}
}

@article{wu2022posteriorqos,
  author = {Di Wu and Qiang He and Xin Luo and Mingsheng Shang and Yi He and Guoyin Wang},
  title = {A Posterior-Neighborhood-Regularized Latent Factor Model for Highly Accurate Web Service {QoS} Prediction},
  journal = {IEEE Trans. Serv. Comput.},
  volume = {15},
  number = {2},
  pages = {793--805},
  year = {2022},
  doi = {10.1109/TSC.2019.2961895}
}

@article{li2024itoperations,
  author = {Jiajia Li and Feng Tan and Cheng He and Zikai Wang and Haitao Song and Pengwei Hu and Xin Luo},
  title = {Saliency-Aware Dual Embedded Attention Network for Multivariate Time-Series Forecasting in Information Technology Operations},
  journal = {IEEE Trans. Ind. Informatics},
  volume = {20},
  number = {3},
  pages = {4206--4217},
  year = {2024},
  doi = {10.1109/TII.2023.3315369}
}

@article{wang2026graphtensor,
  author = {Ling Wang and Ye Yuan and Xin Luo},
  title = {Graph Tensor Convolutional Network},
  journal = {IEEE Trans. Syst. Man Cybern. Syst.},
  volume = {56},
  number = {5},
  pages = {3008--3024},
  year = {2026},
  doi = {10.1109/TSMC.2026.3655418}
}

@article{wang2026timefrequency,
  author = {Ling Wang and Ye Yuan and Xin Luo},
  title = {Advanced High-Order Graph Convolutional Networks with Assorted Time-Frequency Transforms},
  journal = {IEEE/CAA J. Autom. Sinica},
  volume = {13},
  number = {2},
  pages = {394--408},
  year = {2026},
  doi = {10.1109/JAS.2025.125429}
}

\end{document}